\documentclass{ieeeaccess}
\usepackage[T1]{fontenc}
\usepackage{amsmath,amssymb,amsthm}
\usepackage{graphicx}
\usepackage{booktabs}
\usepackage{array}
\usepackage{multirow}
\usepackage{etoolbox}
\usepackage{algorithm}
\usepackage{algorithmic}
\usepackage[nocompress]{cite}
\usepackage{url}
\usepackage[hidelinks,bookmarks=false]{hyperref}

\newcommand{\PdSBrepo}{\url{https://github.com/yaochengchen/PdSB}}
\newtheorem{proposition}{Proposition}
\newcommand{\R}{\mathbb{R}}

\begin{document}

\title{Beyond One-Hot Encoding: Native Potts Discrete Simulated Bifurcation Breaks G-set Max-$k$-Cut Records}

\author{\uppercase{Jiapei Zhuang}\authorrefmark{1} and \uppercase{Yaocheng Chen}\authorrefmark{2}}
\address[1]{Quantum Science Center of Guangdong-Hong Kong-Macao Greater Bay Area, Shenzhen 518045, China (e-mail: jpzhuangphy@gmail.com)}
\address[2]{Instituto de Astronomia, Geof\'isica e Ci\^encias Atmosf\'ericas (IAG-USP), Universidade de S\~ao Paulo, Rua do Mat\~ao 1226, S\~ao Paulo, SP 05508-090, Brazil (e-mail: yaochengchen@usp.br)}
\tfootnote{This work was supported by a FAPESP Postdoctoral Fellowship, Grant No. 25/25586-5.}
\corresp{Corresponding authors: Yaocheng Chen (e-mail: yaochengchen@usp.br) and Jiapei Zhuang (e-mail: jpzhuangphy@gmail.com).}
\history{Manuscript prepared for peer review.}
\doi{Not assigned}
\vol{XX}
\year{2026}

\markboth{Zhuang and Chen: PdSB for Max-$k$-Cut}{Zhuang and Chen: PdSB for Max-$k$-Cut}

\begin{abstract}
A recent comparison on G-set Max-$k$-Cut found that a one-hot Ising machine outperformed all five tested Potts-machine dynamics. We ask whether a different native Potts construction can outperform that reference on the same instances. We introduce Potts discrete simulated bifurcation (PdSB), which combines a regular-simplex state space, discrete local fields and an inelastic wall, without a one-hot penalty. Its vertex interaction exactly represents the standard Potts objective. Under a frozen local field with a unique best-response colour, the constrained minimizer of the local potential equals the corresponding simplex vertex for a sufficiently small positive restoring coefficient. On G1--G5, PdSB with $10^5$ steps achieves mean reference gaps of 0.035\% and 0.032\% for $K=3$ and $K=4$, compared with 0.098\% and 0.180\% for the published one-hot reference, i.e., 2.8 and 5.5 times smaller. A fused graphics processing unit (GPU) implementation reaches a 0.1\% gap 6.8 and 4.8 times faster than a tuned 136-thread central processing unit (CPU) Potts annealer for $K=3$ and $K=4$, and remains 2.7 times faster at $K=8$ for a fixed budget of $10^5$ steps or sweeps. A dedicated PdSB search also exceeds seven published comparison values on G-set, including G81 Max-3-Cut by 106; the solution certificates are publicly archived. These results show that a native Potts machine can outperform the one-hot reference on this benchmark.
\end{abstract}

\begin{keywords}
Combinatorial optimization, GPU computing, graph partitioning, Ising machine, Max-$k$-Cut, Potts model, simulated bifurcation.
\end{keywords}
\maketitle

\section{Introduction}
\IEEEPARstart{G}{iven} an undirected graph with edge weights $w_{ij}$, the Max-$k$-Cut problem asks for a partition of the vertices into $K$ parts that maximizes the total weight of edges whose endpoints receive different colours. Equivalently, it minimizes a $K$-state Potts energy, antiferromagnetic on positive-weight edges~\cite{wu1982}. The problem is NP-hard for every fixed $K\ge2$; classical approximation algorithms use semidefinite relaxations~\cite{frieze1997}. It is the pairwise-conflict core of frequency and channel assignment~\cite{eisenblatter2002,subramanian2008} and of time-slot scheduling: when $w_{ij}\ge0$ is the cost of placing $i$ and $j$ in the same channel or slot, maximizing the cut minimizes the total residual conflict for a fixed number $K$ of resources (Section~\ref{sec:background}). G-set graphs~\cite{helmberg2000,gset} are established benchmarks for Max-Cut and Max-$k$-Cut, with solution-quality references from the multiple search operator heuristic (MOH)~\cite{mahao2017}, parameterized local search~\cite{garvardt2023,garvardt2026}, the parallel evolutionary algorithm framework (PEAF)~\cite{shao2026} and population annealing~\cite{khan2026pamc}.

Ising machines, physical or simulated dynamical systems for low-energy Ising configurations~\cite{mohseni2022,inagaki2016,bohm2019}, have been developed mostly for binary problems. Simulated bifurcation (SB)~\cite{goto2019} uses pumped position--momentum dynamics; its ballistic and discrete variants (bSB and dSB)~\cite{goto2021} introduce perfectly inelastic walls at $|x|=1$ and parallelize well on graphics processing units (GPUs) and field-programmable gate arrays (FPGAs)~\cite{tatsumura2021}. A common one-hot encoding uses $K$ binary variables per graph vertex and a penalty for violating the one-active-label constraint~\cite{lucas2014}. On feasible one-hot states, its objective is exactly equivalent to the standard Potts objective. A planar representation instead uses $K$ phases. With a single cosine interaction it gives a clock model: for $K\ge4$, unequal labels have different pair energies, unlike standard Potts labels~\cite{wu1982,honari2020}. The mismatch comes from the interaction rather than from the phase representation: Cheng and Lin's multi-harmonic oscillator Potts machine (OPM) reproduces the Potts energy at its discrete phase states~\cite{cheng2025}.

Frederiksen, De Prins and Bienstman recently compared five continuous-time Potts-machine models with standard Kuramoto-type coupling on G1--G5 for $K=3,4$~\cite{frederiksen2026}. Their one-hot Ising reference outperformed all five, and the disadvantage of the direct machines increased at $K=4$. Since this comparison covers a single-harmonic coupling class, we ask whether the reference machine's advantage persists for a different native Potts construction on the same instances.

In this paper we introduce \emph{Potts discrete simulated bifurcation} (PdSB), a native Potts machine whose vertex objective exactly represents the standard Potts energy for every $K$, without one-hot penalties or phase discretization. On the same instances, PdSB with $10^5$ steps reduces the published reference machine's mean gap by 2.8-fold for $K=3$ and 5.5-fold for $K=4$. It also improves on one-hot dSB run with the same integrator, showing that the advantage persists when the integration scheme is shared. A native Potts representation can therefore outperform the one-hot reference on the instances where the tested planar dynamics fell behind.

Our construction starts from the geometry of the admissible state space. When channels or slots are interchangeable, only equality of labels matters, and a regular simplex, whose vertices are pairwise equidistant and whose edges connect every pair of labels, preserves this categorical symmetry. The simplex vector representation of Potts variables is classical~\cite{wu1982,frieze1997}; PdSB places dSB's discrete coupling and an inelastic wall on its convex hull. Clock-variable dSB~\cite{chen2026clock} takes a different branch, with nearest-phase coupling in a disk and a radial wall, and our binary dSB GPU work~\cite{chen2026dsbgpu} provides the dense/sparse execution structure reused here.

The contributions are:
\begin{enumerate}
\item \emph{A native Potts algorithm and its mechanism.} PdSB evolves $K-1$ real coordinates per variable with discrete local fields and an inelastic simplex wall. We derive the exact vertex objective, frozen-field vertex selection, binary reduction and the correspondence between ideal zero-momentum vertex fixed points and 1-flip local optima.
\item \emph{Outperforming the one-hot reference.} On the G1--G5 instances and reference metric of~\cite{frederiksen2026}, PdSB attains a smaller mean gap than the published one-hot reference on every instance for both $K$. The shared-integrator comparison and geometric ablations assess the roles of the representation, wall and discrete coupling.
\item \emph{Fast GPU search with little retuning.} Dense tensor-core and sparse colour-count paths share a fused state update and device-side best-colouring tracking. PdSB reaches a 0.1\% target gap 6.8 and 4.8 times faster than a tuned 136-thread central processing unit (CPU) Potts annealer for $K=3$ and $K=4$ (Table~\ref{tab:tts}); at a fixed $10^5$-step/sweep budget the ratio decreases from 8.4 at $K=3$ to 2.7 at $K=8$ (Fig.~\ref{fig:K}). A common $(\Delta t,\xi)=(0.5,0.75)$ attains 23 of the 30 grid-selected mean results on G1--G5, whereas simulated annealing (SA) required successive temperature-grid expansions (Section~\ref{sec:tuning}).
\item \emph{Improved G-set cuts.} A dedicated PdSB search exceeds seven external published comparison values, including G81 Max-3-Cut by 106 (16498), and PdSB outputs match 17 others. We report them separately from the best certificates across methods in the public release~\cite{chen2026records}.
\end{enumerate}

Section~\ref{sec:background} reviews dSB and related Potts formulations, Section~\ref{sec:pdsb} derives PdSB, Section~\ref{sec:gpu} describes the implementation, and Sections~\ref{sec:setup}--\ref{sec:results} present the experiments. Section~\ref{sec:records} relates the search results to the certificate release, and Section~\ref{sec:discussion} discusses scope and limitations.

\section{Background}\label{sec:background}
\subsection{\texorpdfstring{Max-$k$-Cut}{Max-k-Cut}}
Let $G=(V,E)$ have $n$ vertices and weights $w_{ij}=w_{ji}$ (zero for non-edges), and let $W$ be the weighted adjacency matrix. For a colouring $c\in\{1,\dots,K\}^n$, the same-colour weight and the cut are
\begin{equation}
S(c)=\sum_{\{i,j\}\in E} w_{ij}\,[c_i=c_j],\qquad C(c)=W_{\mathrm{tot}}-S(c),\label{eq:cut}
\end{equation}
with $W_{\mathrm{tot}}=\sum_{\{i,j\}\in E}w_{ij}$. Maximizing $C$ is equivalent to minimizing the Potts energy $S$. Weights may be negative (G81 has $\pm1$ weights).

\subsection{Resource allocation and signed preferences}
For nonnegative weights, $S(c)$ is the residual within-resource conflict. A cut increase of $\Delta C$ therefore removes exactly $\Delta C$ units of this penalty at the same $K$. When a proper $K$-colouring exists, the upper bound $C=W_{\mathrm{tot}}$ is attained; otherwise Max-$k$-Cut gives a quantitative compromise among conflicts, which is useful when available channels or time slots cannot all be made conflict-free.

Signed weights additionally express competing separation and co-location preferences. Let $a_{ij}\ge0$ penalize assigning a pair to the same group, and let $b_{ij}\ge0$ penalize assigning it to different groups. Then
\begin{equation}
\begin{aligned}
\mathcal L(c)&=\sum_{\{i,j\}}\big(a_{ij}[c_i=c_j]+b_{ij}[c_i\ne c_j]\big)\\
&=\sum_{\{i,j\}}b_{ij}+S(c),\qquad w_{ij}=a_{ij}-b_{ij}.
\end{aligned}\label{eq:application}
\end{equation}
Minimizing this mixed preference cost is again equivalent to maximizing the signed cut. Positive edges favour separation and negative edges favour co-location. This makes the same solver applicable to conflict-aware grouping with both kinds of pair preference. Balance, capacity and mandatory feasibility constraints are separate from the unconstrained objective in \eqref{eq:cut}.

\subsection{Discrete simulated bifurcation}
For an Ising problem $\min_s -\tfrac12 s^\top J s$, $s\in\{\pm1\}^n$, dSB~\cite{goto2021} evolves positions $x_i$ and momenta $y_i$ by symplectic Euler steps
\begin{align}
y_i &\leftarrow y_i + \Delta t\Big[-\big(a_0-a(t)\big)x_i + c_0\sum_j J_{ij}\,\mathrm{sgn}(x_j)\Big],\label{eq:dsb_y}\\
x_i &\leftarrow x_i + \Delta t\, a_0\, y_i ,\label{eq:dsb_x}
\end{align}
followed by a perfectly inelastic wall: if $|x_i|>1$ then $x_i\leftarrow\mathrm{sgn}(x_i)$ and $y_i\leftarrow0$. The pump $a(t)$ grows from $0$ to $a_0$; as it does, the restoring force $-(a_0-a)x_i$ fades and each $x_i$ bifurcates toward a wall. Using the sign of the neighbours in the coupling (the ``discrete'' variant) instead of their positions (ballistic SB, bSB) reduces the analog error of the continuous relaxation~\cite{goto2021}.

\subsection{Potts machines}
\emph{One-hot encodings} introduce binary variables $\sigma_{ic}$ with $\sum_c\sigma_{ic}=1$ enforced by $A\sum_i(1-\sum_c\sigma_{ic})^2$~\cite{lucas2014}, giving $nK$ spins and fields. \emph{Single-harmonic planar machines} use phases and a cosine pair interaction~\cite{honari2020,wang2019oim}. Their unequal-label interactions coincide only for $K\le3$. The five models studied in~\cite{frederiksen2026} belong to this coupling class, so their comparison does not cover the other direct formulations described next.

\emph{Phase-based Potts dynamics} provide other direct formulations. Cheng and Lin's OPM uses $K-1$ interaction harmonics and $K$th-harmonic injection locking to reproduce the Potts energy at its discrete phases~\cite{cheng2025}. Yun et al.\ describe complex-variable multi-direction bifurcation with $q$ stable phases~\cite{yun2025}. PdSB uses a regular-simplex hull, bilinear discrete-state coupling and an inelastic wall to implement categorical dynamics.

\emph{Simplex-based formulations} also predate PdSB. Regular-simplex vectors are standard in Potts representations and Max-$k$-Cut relaxations~\cite{wu1982,frieze1997}. The free-energy machine~\cite{shen2025fem}, the multiple-choice ordinary differential equation (ODE) formulation~\cite{shao2025ode}, and simplex compilation of standard quadratic programs~\cite{miri2026} provide related continuous formulations. Our contribution is not the embedding itself but its use as the confining region of a discrete-coupling inertial machine.

\section{Potts Discrete Simulated Bifurcation}\label{sec:pdsb}
\subsection{Simplex embedding}
Let $e_1,\dots,e_K\in\R^{K-1}$ be the vertices of a regular simplex centred at the origin and scaled to unit norm, so that
\begin{equation}
\begin{gathered}\langle e_a,e_b\rangle=\frac{K\delta_{ab}-1}{K-1},\\ \textstyle\sum_{c}e_c=0,\qquad \sum_c e_c e_c^{\top}=\frac{K}{K-1}I_{K-1}.\end{gathered}\label{eq:simplex}
\end{equation}
(For $K=2$, $e_{1,2}=\pm1$; for $K=3$ the vertices form an equilateral triangle; numerically they are obtained from the centred identity matrix by a singular value decomposition (SVD).) Colour $c_i$ of vertex $i$ is represented by $x_i=e_{c_i}$, and we define the simplex coupling energy
\begin{equation}
E(x)=\sum_{\{i,j\}\in E}w_{ij}\langle x_i,x_j\rangle .\label{eq:energy}
\end{equation}

\begin{proposition}[exact Potts energy]\label{prop:exact}
For every $K\ge2$ and every colouring $c$, $E(e_{c_1},\dots,e_{c_n})=\big(K\,S(c)-W_{\mathrm{tot}}\big)/(K-1)$. Hence minimizing $E$ over vertex configurations is equivalent to Max-$k$-Cut.
\end{proposition}
\begin{proof}
By \eqref{eq:simplex}, $\langle e_{c_i},e_{c_j}\rangle=(K[c_i=c_j]-1)/(K-1)$; summing with weights $w_{ij}$ gives the claim, and $K/(K-1)>0$.
\end{proof}
This classical identity makes the bilinear vertex objective exact for every $K$. It uses $K-1$ real position coordinates per variable instead of $K$ binary position coordinates in a one-hot machine; neither count includes momenta or implementation buffers. Every colour permutation acts by an orthogonal map on the simplex. Away from readout ties, the vector update and Euclidean wall are equivariant under these permutations. A deterministic tie rule can break this equivariance at degenerate states. By contrast, a single-cosine clock objective has only the dihedral symmetries of its phase polygon for $K\ge4$, whereas engineered multi-harmonic interactions can reproduce the full Potts energy~\cite{cheng2025}.

\subsection{Dynamics}
PdSB applies the kick--drift update of \eqref{eq:dsb_y}--\eqref{eq:dsb_x} to vectors $x_i,p_i\in\R^{K-1}$. Write $V\in\R^{K\times(K-1)}$ for the matrix with rows $e_c^\top$, and let $\widehat x_i=e_{c_i}$ with $c_i=\arg\max_c\langle x_i,e_c\rangle$ (smallest index at a tie). All colours are read before the simultaneous update. With $x_i',p_i^+$ denoting the pre-wall state,
\begin{align}
F_i&=-\sum_j w_{ij}\,e_{c_j}=-\sum_{c}H_{ic}\,e_c,\quad H_{ic}=\sum_{j:\,c_j=c}w_{ij},\label{eq:force}\\
p_i^+&=p_i+\Delta t\big[-(a_0-a_t)\,x_i+c_0F_i\big],\label{eq:p}\\
x_i'&=x_i+\Delta t\,a_0p_i^+,\qquad
(x_i,p_i)\leftarrow\mathcal W(x_i',p_i^+).\label{eq:x}
\end{align}
Here $H_{ic}$ is the weight from vertex $i$ to colour class $c$, and $F_i$ is the negative local gradient evaluated with neighbours fixed at $\widehat x_j$. We use $a_0=1$, $a_t=a_0t/T$ for $t=0,\ldots,T-1$, and $c_0=\xi/\sqrt{\overline q}$, where $\overline q=n^{-1}\sum_{ij}w_{ij}^2>0$. The edgeless case is trivial and is excluded from this normalization. Because the last implemented step has $a_t<a_0$, the case $a=a_0$ considered below refers to the limiting map rather than to a step used in the experiments. The tuned dynamical parameters are $\xi$ and $\Delta t$. Positions and momenta are initialized independently and uniformly in a ball of radius $0.1$; this ball lies inside the simplex for the tested $K\le8$, whose inradius is $1/(K-1)$. For larger $K$ the position radius must be reduced or the positions projected initially. The ballistic variant PbSB replaces \eqref{eq:force} by $F_i=-\sum_jw_{ij}x_j$; PdSB retains discrete coupling throughout.

\subsection{Inelastic simplex wall}
\begin{figure*}[t]
\centering
\includegraphics[width=\textwidth]{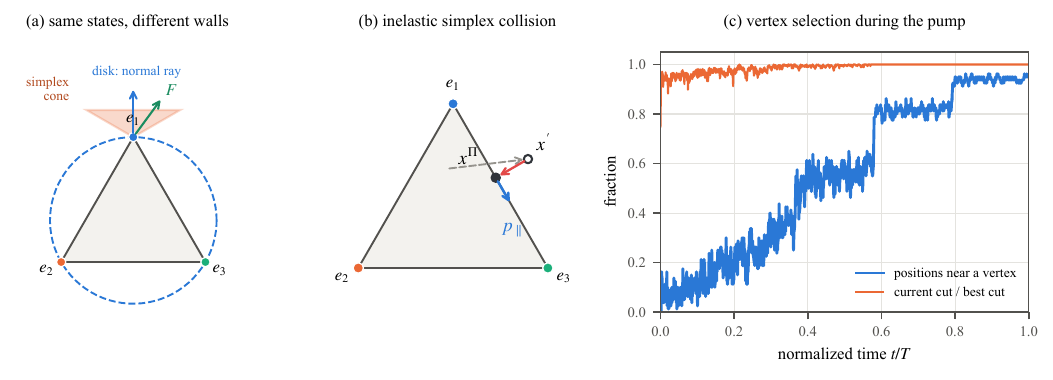}
\caption{(a) For $K=3$, clock-dSB and PdSB have the same three discrete states. At a vertex the disk has a normal ray, whereas the simplex has a normal cone: an oblique field $F$ inside that cone fixes the simplex vertex but leaves a tangential component at the disk wall. (b) An inelastic simplex collision projects $x'$ onto the hull and removes outward residual-normal momentum while retaining facet-tangential motion. (c) Illustrative run on a random graph ($n=80$, edge probability 0.15, $K=3$, $T=3000$, $\varDelta t=0.25$, $\xi=0.75$): positions concentrate near vertices as the restoring term decreases.}
\label{fig:geometry}
\end{figure*}

The state space is the convex hull $\Delta=\mathrm{conv}\{e_1,\dots,e_K\}$. Its barycentric coordinates are
\begin{equation}
b_c(x)=\frac{(K-1)\langle x,e_c\rangle+1}{K},\quad \textstyle\sum_c b_c=1,\quad x=\sum_c b_c e_c,\label{eq:bary}
\end{equation}
and $x\in\Delta$ if and only if $b(x)\ge0$. By \eqref{eq:simplex}, $\|b(x)-b(x')\|^2=\tfrac{K-1}{K}\|x-x'\|^2$, so this affine map is a scaled isometry onto $\sum_cb_c=1$. Thus $x^\Pi=\Pi_\Delta(x')=V^\top\beta$, where
\begin{equation}
\beta_c=\max\{b_c(x')-\theta,0\},\qquad
\sum_c\max\{b_c(x')-\theta,0\}=1.\label{eq:threshold}
\end{equation}
Michelot's active-set iteration~\cite{michelot1986} finds $\theta$ in at most $K$ rounds in exact arithmetic: start with all coordinates active, set $\theta=(\sum_{c\in A}b_c-1)/|A|$, remove coordinates with $b_c\le\theta$, and repeat until the active set is unchanged. It is equivalent to the sort-based projection~\cite{duchi2008}. The ideal wall acts whenever $x'\notin\Delta$:
\begin{equation}
x\leftarrow x^\Pi,\quad \hat n=\frac{x'-x^\Pi}{\|x'-x^\Pi\|},\quad
p\leftarrow p^+-\max(\langle p^+,\hat n\rangle,0)\hat n .\label{eq:wall}
\end{equation}
Otherwise $(x,p)=(x',p^+)$. The projection residual belongs to the outward normal cone at $x^\Pi$. Equation~\eqref{eq:wall} removes only the positive momentum component along this residual and preserves its orthogonal complement. At a collision in the relative interior of one facet, the preserved part is the facet-tangential momentum (Fig.~\ref{fig:geometry}a). At an edge or vertex, where several facets can be active, the single-residual rule is not a projection of the momentum onto the full tangent cone; any remaining outward motion produces another collision at the next drift. The rule is dissipative, since for $\alpha=\langle p^+,\hat n\rangle$,
\begin{equation}
\|p\|^2=\|p^+\|^2-\max\{\alpha,0\}^2.\label{eq:dissipation}
\end{equation}
This extends the normal-momentum removal of the radial clock-dSB wall~\cite{chen2026clock} to a polytope.

A collision is triggered only when $\min_cb_c(x')<-\tau$, with $\tau=10^{-4}$, to avoid normalizing roundoff-sized residuals at facets. It can therefore leave a point slightly outside the mathematical hull. All exact geometric statements below use $\tau=0$ and exact arithmetic. The readout is the vertex with largest barycentric coordinate, regardless of whether a wall event occurs.

For $K=2$, $\Delta=[-1,1]$ and the readout is $\operatorname{sgn}(x)$ up to the tie rule. A drift from a feasible point to outside the interval has outward scalar momentum, which \eqref{eq:wall} resets to zero while clamping $x$ to $\pm1$. With $J=-W$, the same schedule, initial state and tie rule, the ideal update is exactly binary dSB. The positive wall tolerance must also be matched if finite-precision implementations are compared.

\subsection{Local fields and geometric vertex selection}
With neighbours fixed, define $\lambda=a_0-a>0$ and the local potential
\begin{equation}
U_i(x;\lambda)=\frac{\lambda}{2}\|x\|^2-c_0\langle F_i,x\rangle,
\qquad x\in\Delta.\label{eq:localpotential}
\end{equation}
Its negative gradient is the kick force. Completing the square gives the unique constrained minimizer $x_i^\star(\lambda)=\Pi_\Delta(c_0F_i/\lambda)$. The restoring term is positive and decreases to zero under our pump; it is not a negative radial potential that makes every vertex an attractor. By \eqref{eq:simplex} and \eqref{eq:force},
\begin{equation}
\langle e_c,F_i\rangle=\frac{d_i-K H_{ic}}{K-1},\qquad d_i=\sum_jw_{ij},\label{eq:best}
\end{equation}
so the best-response colour minimizes $H_{ic}$, and changing $c_i=a$ to $b$ changes the cut by
\begin{equation}
 C(c_{i\to b})-C(c)=H_{ia}-H_{ib}.\label{eq:gain}
\end{equation}
Every pair of simplex vertices forms an edge, so the geometric edge directions represent all single-variable colour changes equally.

\begin{proposition}[frozen-field vertex selection]\label{prop:selection}
Fix $F_i$ and $c_0>0$. As $\lambda\downarrow0$, every accumulation point of $x_i^\star(\lambda)$ lies in the convex hull of the vertices maximizing $\langle F_i,e_c\rangle$. If the maximizing colour $c^\star$ is unique, $x_i^\star(\lambda)=e_{c^\star}$ for all sufficiently small positive $\lambda$.
\end{proposition}
\begin{proof}
The quadratic term tends uniformly to zero on the compact simplex, so limits of minimizers minimize $-\langle F_i,x\rangle$. Its minimizers form the exposed face spanned by the maximizing vertices. For uniqueness, let $g_b=\langle F_i,e_{c^\star}-e_b\rangle>0$. The projection condition at $e_{c^\star}$ is $\langle c_0F_i/\lambda-e_{c^\star},e_b-e_{c^\star}\rangle\le0$ for every $b\ne c^\star$. By \eqref{eq:simplex} this holds whenever $\lambda\le c_0(K-1)\min_{b\ne c^\star} g_b/K$.
\end{proof}

The simplex also distinguishes its vertices by radius. For barycentric weights $\beta_c\ge0$, $\sum_c\beta_c=1$, \eqref{eq:simplex} gives
\begin{equation}
\left\|\sum_c\beta_ce_c\right\|^2
=\frac{K\sum_c\beta_c^2-1}{K-1}\le1,\label{eq:radius}
\end{equation}
with equality only at a vertex. A disk instead has a continuum of unit-norm boundary points. In PdSB, vertex selection follows from the local field and the vanishing positive restoring term, rather than from maximizing a negative radial potential.

The hull therefore supplies vertex selection for a generic nonzero local field without an extra locking strength. With tied best colours the limiting minimizer can lie on a face, and with $F_i=0$ it stays at the centre. Moreover, an inertial trajectory with changing neighbour colours need not track these constrained minimizers. Proposition~\ref{prop:selection} describes the local geometry only; it does not imply that every finite run ends at a vertex or that the Potts objective decreases monotonically.

\begin{proposition}[stationary configurations]\label{prop:fixed}
Consider the ideal wall ($\tau=0$), $a=a_0$, $c_0>0$, feasible positions $x_i=e_{c_i}$ and zero momenta $p_i=0$. The full state $(x,p)$ is fixed by a PdSB step for any $\Delta t>0$ if and only if $c$ is 1-flip locally optimal, meaning no single colour change decreases $S$.
\end{proposition}
\begin{proof}
The kick gives $p_i^+=\Delta t\,c_0F_i$ and the drift gives $x_i'=e_{c_i}+sF_i$, with $s=a_0c_0\Delta t^2>0$. The Euclidean projection returns $e_{c_i}$ if and only if $F_i$ belongs to its normal cone $N_{c_i}=\{d:\langle d,e_{c_i}-e_b\rangle\ge0\ \forall b\}$. If $F_i\ne0$ is in this cone, the residual is parallel to $p_i^+$, so the wall removes all momentum; $F_i=0$ is already fixed. If $F_i$ is outside the cone, projection does not return the vertex. Finally, $\langle F_i,e_{c_i}-e_b\rangle=K(H_{ib}-H_{ic_i})/(K-1)$, so cone membership for every $i$ is exactly the 1-flip condition from \eqref{eq:gain}.
\end{proof}

Proposition~\ref{prop:fixed} concerns zero-momentum vertex fixed points only. The actual anneal ends before $a=a_0$, can retain momentum, and records the best colouring from any earlier step. The 1-flip optimality of the saved solutions is therefore verified directly (Section~\ref{sec:records}).

\subsection{Relationship to clock-variable dSB}\label{sec:clockrelation}
PdSB and clock-variable dSB~\cite{chen2026clock} share the pumped kick--drift skeleton, nearest-state coupling and dissipative wall principle. Their geometries serve different objectives (Table~\ref{tab:geometry}). For $K=2$, PdSB is dSB; clock-dSB is also dSB on its invariant real subspace with real couplings and initial states. For $K=3$, both discrete state sets are the same equilateral triangle up to an orthogonal transformation, while their triangle and disk walls differ. For $K\ge4$, even their bilinear vertex objectives differ: a simplex represents standard Potts equality, while a circle with nearest-phase coupling represents cosine-dependent clock interactions. PdSB is therefore a separate geometric extension of the binary update.

The normal-cone condition makes the wall distinction precise even at $K=3$. A simplex vertex absorbs any zero-momentum final-pump local field in its full normal cone. At the same vertex on a disk, the normal cone is only the ray $\{\rho e_c:\rho\ge0\}$; a tangential field component survives and moves the position. Thus a decoded best-response colour can remain in motion at a radial wall, whereas its simplex vertex is fixed under the conditions of Proposition~\ref{prop:fixed}. Whether this distinction improves cut values is an empirical question, examined in Section~\ref{sec:results}.

\begin{table*}[t]
\centering\small
\caption{Two geometric extensions of dSB. The clock column refers to the single-cosine, radial-wall algorithm, not to all phase-based Potts machines.}\label{tab:geometry}
\begin{tabular}{@{}>{\raggedright\arraybackslash}p{0.17\textwidth}>{\raggedright\arraybackslash}p{0.38\textwidth}>{\raggedright\arraybackslash}p{0.39\textwidth}@{}}
\toprule
Property & Clock-variable dSB & PdSB\\
\midrule
Discrete states & $K$ unit-circle phases & $K$ regular-simplex vertices\\
Real position coordinates & 2 for general $K$ & $K-1$\\
Pair interaction & $\cos(\theta_i-\theta_j)$ & $(K\delta_{c_i c_j}-1)/(K-1)$\\
Confining region & Unit disk & Simplex convex hull\\
Collision direction & Radial outward normal & Euclidean projection residual\\
Label geometry & Cyclic order; small angular moves follow neighbours & All label pairs are equal-length edges\\
Vertex selection & Disk boundary has a continuum of directions & A generic frozen linear field selects one hull vertex\\
Typical coupling work & Dense Hermitian matrix product & Dense colour-count product or sparse label gather\\
\bottomrule
\end{tabular}
\end{table*}

\begin{algorithm}[t]
\caption{PdSB for Max-$k$-Cut (one replica; the GPU kernel runs $R$ replicas with individual $\xi,\Delta t$)}\label{alg:pdsb}
\begin{algorithmic}[1]
\REQUIRE $W$, $K$, steps $T$, $\xi$, $\Delta t$; simplex vertices $e_c$ \eqref{eq:simplex}
\ENSURE best colouring $c^\star$ seen along the trajectory
\STATE $c_0\leftarrow\xi/\sqrt{\overline q}$; initialize feasible $x_i$ and small $p_i$
\STATE $c_i\leftarrow\arg\max_c\langle x_i,e_c\rangle$; $c^\star\leftarrow c$
\FOR{$t=0,\dots,T-1$}
\STATE $H\leftarrow W\,\mathrm{onehot}(c)$ \hfill(dense product or sparse gather)
\STATE $S\leftarrow\frac12\sum_iH_{ic_i}$; \textbf{if} $S<S(c^\star)$ \textbf{then} $c^\star\leftarrow c$
\STATE $a\leftarrow a_0t/T$
\FOR{each vertex $i$ (in parallel)}
\STATE $p_i\leftarrow p_i+\Delta t[-(a_0-a)x_i-c_0\sum_cH_{ic}e_c]$
\STATE $x_i\leftarrow x_i+\Delta t\,a_0p_i$
\STATE $b\leftarrow((K-1)Vx_i+1)/K$ \hfill($V$: rows $e_c^\top$)
\IF{$\min_cb_c<-\tau$}
\STATE $\beta\leftarrow$ Michelot projection of $b$; $x_i'\leftarrow x_i$; $x_i\leftarrow V^\top\beta$
\STATE $\hat n\leftarrow(x_i'-x_i)/\|x_i'-x_i\|$; $p_i\leftarrow p_i-\max(\langle p_i,\hat n\rangle,0)\hat n$
\ENDIF
\STATE $c_i\leftarrow\arg\max_c\langle x_i,e_c\rangle$
\ENDFOR
\ENDFOR
\STATE \textbf{if} $S(c)<S(c^\star)$ \textbf{then} $c^\star\leftarrow c$; \textbf{return} $c^\star$
\end{algorithmic}
\end{algorithm}

\section{GPU Implementation}\label{sec:gpu}
Following the product-and-update execution structure of our binary GPU dSB work~\cite{chen2026dsbgpu} and clock extension~\cite{chen2026clock}, Algorithm~\ref{alg:pdsb} maps onto three kernels per step, with $R$ independent replicas stored contiguously within each vertex row so that consecutive threads access consecutive replicas.

\emph{Coupling.} Algebraically the force is the bilinear product $-W\widehat X$, with $K-1$ columns in $\widehat X$. The implementation factors it as $-HV$, where $H=W\,\mathrm{onehot}(c)$ has $K$ columns per replica. These one-hot arrays are only coupling buffers; they add no dynamical variables or penalty terms. For integer weights with $\max_i\sum_j|w_{ij}|\le2048$, the matrix inputs, integer partial sums and outputs are exactly representable in half precision (FP16). The dense product uses FP16 tensor cores with single-precision (FP32) accumulation and reduced-precision reduction disabled, making $H$ exact under these conditions. For $n>4096$, a compressed sparse row (CSR) gather computes $H$ directly from labels in FP32 and needs no one-hot buffer. This path is exact for integer weights when the absolute row sums are at most $2^{24}$, which holds for the tested graphs. For general real weights $H$ is exact only to floating-point precision, and the subsequent vector dynamics is floating-point in either path.

\emph{Fused step.} One kernel, templated on $K\in\{3,4,5,6,8\}$, performs for each (vertex, replica): the energy contribution $H_{ic_i}$ of the current colouring, the commit of the previous step's colouring to the best-colouring buffer if that step improved the replica's energy, the update \eqref{eq:p}--\eqref{eq:x}, the simplex wall with Michelot projection in registers, and the new colour and one-hot row. Partial energies are reduced per block without atomics; a second small kernel sums them per replica in a fixed order, updates the best energy and sets the commit flag. Since $\sum_iH_{ic_i}=2S(c)$, the energy of every colouring comes for free with the general matrix multiplication (GEMM), and the best colouring of every replica is tracked at \emph{every} step. Two colour buffers alternate (ping-pong) so that the improved colouring of step $t-1$ is still available when its improvement is known at step $t$.

\emph{Batching and graphs.} Every replica carries its own $(\xi,\Delta t)$, so a full hyper-parameter grid runs as a single batch that shares one GEMM per step. Chunks of 200 steps are captured as a CUDA graph and replayed; the step counter lives on the device so the same graph serves all chunks.

\emph{Verification.} Our self-tests compare the fused and reference PyTorch steps, including dense and sparse coupling. A shared wall tolerance reduces spurious collision differences near facets, although rounding and readout ties can still make long trajectories diverge. In the recorded experiments, the best cut tracked on the device was compared with an independent double-precision (FP64) recomputation from the edge list and agreed in every run. Reported cuts use these recomputed values.

\emph{Dependence on $K$.} Forming colour counts by direct label-indexed accumulation would cost $O(m+nK)$ per replica. Our sparse CUDA kernel instead checks all $K$ labels per edge to keep accumulators in registers, giving $O(mK+nK)$ work. Direct vertex transforms and the at-most-$K$ Michelot rounds used for $K\le8$ require $O(nK^2)$ additional work. Thus this implementation has a bound of $O(mK+nK^2)$ per sparse step, while the dense colour-count product costs $O(n^2K)$. The general reference projection uses sorting for $K>8$, taking $O(K\log K)$ per variable for that projection alone.

\emph{Throughput.} On one GH200 GPU, for G1 ($n=800$, $m=19{,}176$) and $K=4$, a PdSB step costs $0.157$, $0.038$ and $0.032\,\mu$s per replica at batch sizes $R=100$, $900$ and $7{,}700$, i.e.\ about $40$\,ps per variable update at large batch, 23 times less than the same algorithm in PyTorch ($0.74\,\mu$s). A $10^5$-step run on G1--G5 costs $2.5$\,ms ($K=3$) and $3.7$\,ms ($K=4$) amortized over a batch of 1000.

\section{Experimental Setup}\label{sec:setup}
\subsection{Instances and metric}
We use G-set graphs~\cite{helmberg2000,gset}: G1--G5 (random, $n=800$, $m=19{,}176$, unit weights), G43 ($n=1000$), G22 ($n=2000$), G55 ($n=5000$), G70 ($n=10{,}000$) and the toroidal G81 ($n=20{,}000$, $m=40{,}000$, weights $\pm1$), with $K\in\{3,4,5,6,8\}$. A \emph{run} is one independent trajectory, scored by its best observed cut. We report the \emph{reference gap} $100(C_{\mathrm{ref}}-C)/C_{\mathrm{ref}}$ in percent, rather than a certified optimality gap. For G1--G5 with $K=3,4$, $C_{\mathrm{ref}}$ is the MOH value~\cite{mahao2017} used in~\cite{frederiksen2026}; the later G1 and G2 Max-4-Cut values are one larger~\cite{shao2026}, so slightly negative gaps can occur. For other plots the reference is the best value found in the main experiments, as stated in each caption. These frozen plotting references differ from the release comparisons in Section~\ref{sec:records}. Main performance comparisons use unpolished trajectory outputs; the dedicated search also checked optional 1-flip polishing separately.

\subsection{Methods}
\begin{itemize}
\item \textbf{PdSB} (fused CUDA kernel) and the same algorithm in PyTorch.
\item \textbf{Ablations} sharing the PdSB integrator: PbSB (continuous coupling), PdSB with a spherical wall $\|x\|\le1$ instead of $\Delta$, and \emph{clock-dSB} (planar embedding, single-cosine interaction and circular wall, using the radial-wall construction of~\cite{chen2026clock}); \textbf{one-hot dSB} runs the same integrator on the $nK$-spin penalty encoding~\cite{lucas2014}. The clock ablation belongs to the coupling class of the models in~\cite{frederiksen2026} but does not reproduce their dynamics.
\item \textbf{Reference Ising machine (ref-IM)} of~\cite{frederiksen2026}, re-implemented from its Eq.~(9) (sigmoid coherent Ising machine [CIM] with sign coupling, one-hot encoding with field scaling $\zeta$, Euler--Maruyama with $\Delta t=10^{-3}$, noise $10^{-4}$, $\alpha=-50$, linear $\beta$ schedule, $10^6$ steps) on its published grid of $(B/A)n$ and $\zeta$, extended above it on G1 because our optimum lay on the grid edge. Colours are decoded by $\arg\max$, which always yields a valid colouring. We compare mainly with the published ref-IM and nonequilibrium-condensate Potts machine (NEC PM) numbers (Supp.\ Tables S7.28--S7.29 of~\cite{frederiksen2026}) and use our implementation for a reproduction check and for timing.
\item \textbf{Potts SA}~\cite{kirkpatrick1983}: heat-bath single-vertex updates over all $K$ colours, random sweep order, geometric temperature schedule $T_0\to T_1$, incremental local fields, compiled with Numba and run on 136 threads of the two Grace CPUs. Its temperature grid was expanded in successive stages and tuned per graph. Dense G1--G5 instances tend to favour warmer final temperatures, whereas sparse frustrated G55 and G81 instances favour much colder starts ($T_0=0.25$--$0.5$, $T_1=0.05$); Section~\ref{sec:tuning} documents this search history.
\end{itemize}
All GPU methods use the same experimental framework and precision policy, with CUDA-graph execution where applicable. The fused PdSB path has dedicated update and energy-reduction kernels.

\subsection{Protocol}
For each method, graph, $K$ and budget, each hyper-parameter setting (Appendix) is run 100 times (E1 for $K=3,4$; E3 for $K=5,6,8$; E4 for larger graphs). The setting with the smallest mean gap is selected. Main G1--G5 quality comparisons use fresh seeds and 1000 validation runs per graph (E1v, E3v). Differences use the one-sided Mann--Whitney $U$ test~\cite{mannwhitney1947} on per-run gaps, with the alternative that PdSB has smaller gaps. Tests are performed per instance (graph and colour count); the reported $p$ values are unadjusted for multiple comparisons and do not by themselves establish generalization to other graph families. Separate timing runs (E2L: 1000 runs per budget; E4L: 200) measure batch wall-clock time divided by the number of runs, $\tau_{\mathrm{run}}$, with no other job on the node. With empirical success fraction $p$, we report the restart-based time-to-solution (TTS) throughput estimate
\begin{equation}
\mathrm{TTS}_{99}=\tau_{\mathrm{run}}\,
\frac{\ln(0.01)}{\ln(1-p)},\qquad 0<p<1,\label{eq:tts}
\end{equation}
following~\cite{ronnow2014}. For the small-graph timing comparison, each timing job uses the previously selected setting and we minimize over tested budgets, then average geometrically over graphs. The colour-count comparison in Fig.~\ref{fig:K} instead fixes the budget at $10^5$ steps or sweeps. We set $\mathrm{TTS}_{99}=\infty$ for $p=0$, which indicates no observed success within the tested budgets rather than a zero success probability, and $\mathrm{TTS}_{99}=\tau_{\mathrm{run}}$ for $p=1$. The restart count is not rounded to an integer, so $\mathrm{TTS}_{99}$ is a throughput estimate rather than a guaranteed 99\% completion time. It measures amortized batch throughput, not the latency of an isolated trajectory, and excludes the parameter-search budget. A PdSB step and an SA sweep are different operations, and GPU/CPU ratios refer to these specific implementations and hardware.

\subsection{Hardware}
All experiments ran on a node with two NVIDIA GH200 superchips (Hopper GPU with 144\,GB HBM3e and a 72-core Grace CPU each), CUDA~13.0 and PyTorch. Each GPU job used one GPU; SA used 136 CPU threads across the two CPUs. Time comparisons are not normalized for power or hardware cost. The main experiments used 12.1 GPU-hours and 4.4 CPU-hours (136 threads); the dedicated search of Section~\ref{sec:records} used 4.8 further GPU-hours.

\section{Results}\label{sec:results}
\subsection{Comparison with the reference Ising machine}
\begin{figure*}[t]
\centering
\includegraphics[width=\textwidth]{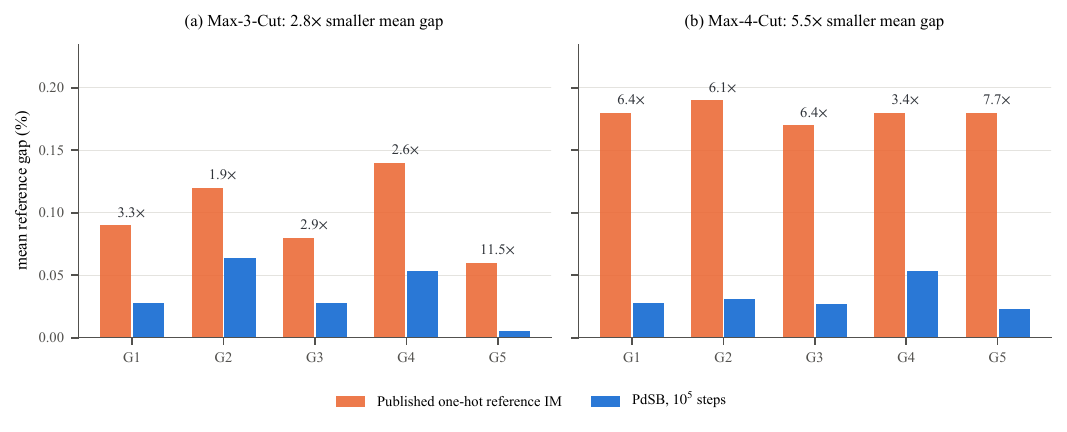}
\caption{PdSB surpasses the published one-hot reference of~\cite{frederiksen2026} on each G1--G5 instance for $K=3,4$. PdSB uses $10^5$ steps and 1000 fresh validation runs per graph; published reference values use 100 runs at their selected $10^5$--$10^6$-step budgets. Bars show mean gaps to the same MOH reference values. The annotations give the ratio of the published reference mean gap to the PdSB mean gap.}
\label{fig:onehot}
\end{figure*}

Figure~\ref{fig:onehot} and Table~\ref{tab:main} show the main result. The one-hot reference in~\cite{frederiksen2026} outperformed all five Potts-machine models tested there, yet PdSB obtains a smaller mean gap on every G1--G5 instance for both $K=3$ and $K=4$. Averaged across graphs, $10^5$ PdSB steps yield gaps of 0.035\% and 0.032\%, compared with the published reference's 0.098\% and 0.180\%: 2.8-fold and 5.5-fold smaller. Even with $10^4$ steps, PdSB reaches 0.067\% and 0.081\%, still below the published reference values.

We also reimplemented the reference machine to check the published values and to measure its run time. On G1 at $10^6$ steps its mean gaps are 0.142\% and 0.177\%, versus PdSB's 0.028\% for both $K$ at $10^5$ steps ($p<10^{-265}$). The reproduction agrees with the published $K=4$ results but is weaker at $K=3$; consequently the published values are used for the main quality claim. One-hot dSB uses the same integration scheme as PdSB and still has gaps two to five times larger ($p<10^{-39}$ on every graph and $K$), supporting a benefit from the native representation. PdSB also attains 16804 and 16810 on G1 and G2 for $K=4$, matching the improved values of~\cite{shao2026}.

Potts SA with a tuned schedule is better per sweep: at $10^5$ sweeps its mean gap is 0.028\% ($K=3$) and 0.025\% ($K=4$), and the Mann--Whitney test does not favour PdSB at equal step counts on any of the ten instances. These are results after the extended temperature search; the initial transferred SA settings were markedly weaker on several large graphs (Section~\ref{sec:tuning}). The two methods are compared on time in Section~\ref{sec:tts}.

\begin{table}[t]
\centering
\caption{Mean reference gap (\%) on G1--G5 (average of the five graphs; fresh validation runs, 1000 per graph; published values: 100 runs). Time: wall-clock per run, amortized over the batch. The reproduced ref-IM row covers G1 only; the published ref-IM row supplies the main quality comparison.}
\label{tab:main}
\setlength{\tabcolsep}{4pt}
\begin{tabular}{@{}llccc@{}}
\toprule
Method & Steps & $K=3$ & $K=4$ & ms/run ($K{=}3$/$4$)\\
\midrule
\multirow{3}{*}{PdSB (fused)} & $10^3$ & 0.210 & 0.228 & 0.03/0.04\\
 & $10^4$ & 0.067 & 0.081 & 0.25/0.38\\
 & $10^5$ & \textbf{0.035} & \textbf{0.032} & 2.5/3.7\\
\midrule
\multirow{2}{*}{One-hot dSB} & $10^4$ & 0.151 & 0.258 & 2.1/2.7\\
 & $10^5$ & 0.073 & 0.168 & 21/26\\
Ref-IM, ours (G1 only) & $10^6$ & 0.142 & 0.177 & 177/223\\
Ref-IM, published~\cite{frederiksen2026} & $10^5$--$10^6$ & 0.098 & 0.180 & --\\
NEC PM, published~\cite{frederiksen2026} & $10^5$--$10^6$ & 0.25 & 3.28 & --\\
\midrule
\multirow{2}{*}{Potts SA (136 thr.)} & $10^4$ & 0.053 & 0.069 & 2.3/2.6\\
 & $10^5$ & 0.028 & 0.025 & 22/24\\
\bottomrule
\end{tabular}
\end{table}

\subsection{What makes PdSB work: ablations}
Table~\ref{tab:ablation} separates the embedding, wall and coupling at $10^4$ steps, with each variant tuned on its own grid. At $K=3$, the clock and simplex vertices coincide up to rotation or reflection, so the triangle-versus-disk comparison tests the wall with the discrete interaction held fixed. The mean gaps are close (0.067\% for the simplex wall and 0.064\% for both circular variants), so the simplex wall gives no advantage at $K=3$. At $K=4$, clock-dSB has a 3.945\% Potts reference gap, consistent with the mismatch between its cosine interaction and the evaluated equality objective. With the simplex embedding held fixed, replacing its hull by a sphere raises the gap from 0.081\% to 0.102\%, supporting a wall benefit in this setting. A generic linear field selects a simplex vertex but an arbitrary direction on a sphere (Section~\ref{sec:clockrelation}). PbSB is weaker (about 0.12\% for both $K$), supporting discrete coupling for these instances and budgets.

\begin{table}[t]
\centering
\caption{Ablations at $10^4$ steps: mean gap (\%) on G1--G5, fresh runs. All variants share the PdSB integrator and are tuned on their own grids.}
\label{tab:ablation}
\setlength{\tabcolsep}{4pt}
\begin{tabular}{@{}lllcc@{}}
\toprule
Variant & Embedding & Wall / coupling & $K=3$ & $K=4$\\
\midrule
PdSB & simplex & simplex / discrete & 0.067 & \textbf{0.081}\\
PdSB-sphere & simplex & sphere / discrete & 0.064 & 0.102\\
Clock-dSB & planar & circle / discrete & 0.064 & 3.945\\
PbSB & simplex & simplex / continuous & 0.124 & 0.123\\
One-hot dSB & one-hot & box / discrete & 0.151 & 0.258\\
\bottomrule
\end{tabular}
\end{table}

\subsection{Parameter reuse and tuning effort}\label{sec:tuning}
\begin{figure*}[t]
\centering
\includegraphics[width=\textwidth]{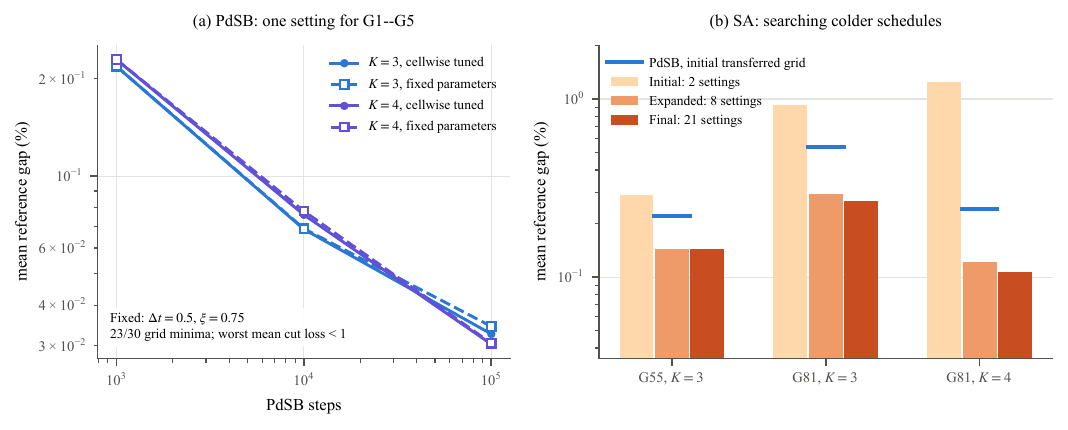}
\caption{Parameter reuse and the SA tuning history, from archived 100-run tuning batches. (a) Mean gaps on G1--G5 for $K=3,4$: a common PdSB setting $(\varDelta t,\xi)=(0.5,0.75)$ nearly overlays the cellwise tuned curves. It is grid-best in 23 of 30 cells and loses at most 0.94 in mean cut. (b) On three sparse frustrated instances at $10^5$ SA sweeps, minima over the initial two settings, the eight-setting expanded grid and the 21-setting final grid show the benefit of searching colder schedules. Blue horizontal marks give the original PdSB transferred-grid results. Both panels use the tuning runs and the same reference values as the main analysis.}
\label{fig:tuning}
\end{figure*}

PdSB also needs little tuning. Figure~\ref{fig:tuning}a audits the 100-run E1 tuning batches on G1--G5, $K=3,4$, and $10^3,10^4,10^5$ steps: 30 graph/colour/budget cells. The common setting $(\Delta t,\xi)=(0.5,0.75)$ attains the minimum mean gap in 23 cells. Across all 30 cells, its extra gap relative to the cellwise grid minimum averages only 0.00072 percentage points and never exceeds 0.0062 percentage points; the largest loss in mean cut is 0.94. Furthermore, the original nine-point PdSB grid already contains a minimizer for every cell, so expanding it to 30 points does not improve these selected minima. Within G1--G5, PdSB therefore needs little instance-specific retuning. This audit uses the tuning runs, whereas the main quality results use fresh validation runs.

SA, in contrast, required a graph-dependent temperature search. Its initial two settings, $T_0\in\{2,4\}$ and $T_1=0.2$, were expanded to 18 and then 41 settings on G1--G5. In the final E1 grid, 19 of the 20 graph/colour/budget selections at $10^4$ and $10^5$ sweeps use $T_1>0.2$. Sparse frustrated graphs require a different regime: the large-graph search expands from two to eight and then 21 settings, including $T_0=0.25,0.35,0.5$ and $T_1=0.01,0.02,0.035,0.05$. The selected G55 and G81 schedules start much colder than the settings initially transferred from the smaller graphs.

Figure~\ref{fig:tuning}b quantifies the consequence at a fixed $10^5$ sweeps. Restricting the final archive to the initial two settings gives mean gaps of 0.290\% on G55 ($K=3$), 0.923\% on G81 ($K=3$), and 1.247\% on G81 ($K=4$). The expanded searches reduce these to 0.143\%, 0.267\% and 0.107\%, respectively, using the same fixed reference values as the main plots. The selected schedules are $(T_0,T_1)=(0.5,0.05)$, $(0.35,0.05)$ and $(0.25,0.05)$. A strong SA baseline on these graphs therefore requires a colder schedule, whereas PdSB's initial parameter set transfers more readily (blue marks in Fig.~\ref{fig:tuning}b).

The time-to-solution results below exclude parameter search and therefore compare tuned solvers; the lower tuning effort of PdSB is an additional practical benefit. For larger $K$ and long runs on sparse graphs, PdSB also benefits from adjusting its gain and time step.

\subsection{Time to solution}\label{sec:tts}
\begin{figure*}[t]
\centering
\includegraphics[width=\textwidth]{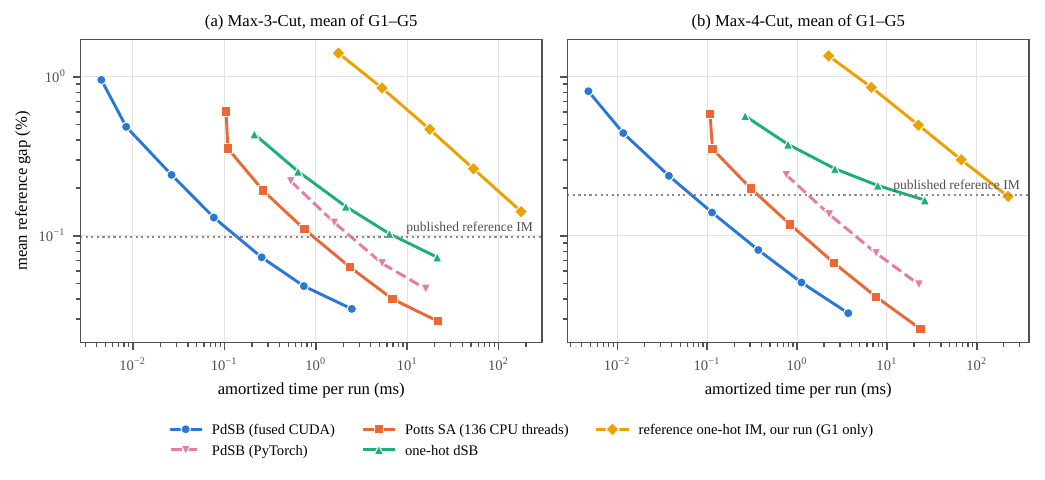}
\caption{Mean gap on G1--G5 versus wall-clock time per run (1000 runs per budget; budgets $10^2$--$10^5$ steps or sweeps, $10^4$--$10^6$ for the reference IM, which was timed on G1 only). The dotted line is the published reference-IM gap~\cite{frederiksen2026}. SA ran on 136 CPU threads, all other methods on one GH200 GPU.}
\label{fig:tq}
\end{figure*}

Fig.~\ref{fig:tq} plots the mean gap against wall-clock time per run for all budgets, and Table~\ref{tab:tts} gives $\mathrm{TTS}_{99}$. The fused kernel moves the PdSB curve about one decade to the left of the PyTorch version, and PdSB has the lowest $\mathrm{TTS}_{99}$ for every target. Against SA the speed-up is 6.8--6.9 times for $K=3$ and 4.4--4.8 times for $K=4$ at the 0.1\% and 0.05\% targets, and 5.6 and 3.2 times for reaching the fixed reference cut. On G1 at the 0.1\% target, our reproduced ref-IM requires 2441\,ms ($K=3$) and 10545\,ms ($K=4$), versus 0.52\,ms and 1.31\,ms for PdSB under the same amortized timing metric: factors of approximately $4.7\times10^3$ and $8.1\times10^3$. These runtime ratios use our reimplementation. One-hot dSB never reaches 0.03\% for $K=4$ within $10^5$ steps.

\begin{table}[t]
\centering
\caption{$\mathrm{TTS}_{99}$ (ms) on G1--G5 (geometric mean over graphs; ref-IM: G1 only). $\infty$: at least one contributing graph has no observed success at any tested budget. Ratios use unrounded estimates. The zero-gap target is the frozen reference cut, not necessarily the latest best-known cut.}
\label{tab:tts}
\setlength{\tabcolsep}{3.2pt}
\begin{tabular}{@{}llrrrrr@{}}
\toprule
$K$ & Target & PdSB & SA & One-hot & Ref-IM & SA/PdSB\\
\midrule
\multirow{3}{*}{3} & $\le0.1\%$ & \textbf{0.8} & 5.3 & 40 & 2441 & 6.8\\
 & $\le0.05\%$ & \textbf{3.2} & 22.3 & 177 & 11709 & 6.9\\
 & fixed ref. & \textbf{33.7} & 190 & 15872 & $\infty$ & 5.6\\
\midrule
\multirow{3}{*}{4} & $\le0.1\%$ & \textbf{1.5} & 7.4 & 2521 & 10545 & 4.8\\
 & $\le0.05\%$ & \textbf{5.7} & 25.2 & $\infty$ & 68105 & 4.4\\
 & fixed ref. & \textbf{202} & 639 & $\infty$ & $\infty$ & 3.2\\
\bottomrule
\end{tabular}
\end{table}

\subsection{More colours}
\begin{figure*}[t]
\centering
\includegraphics[width=\textwidth]{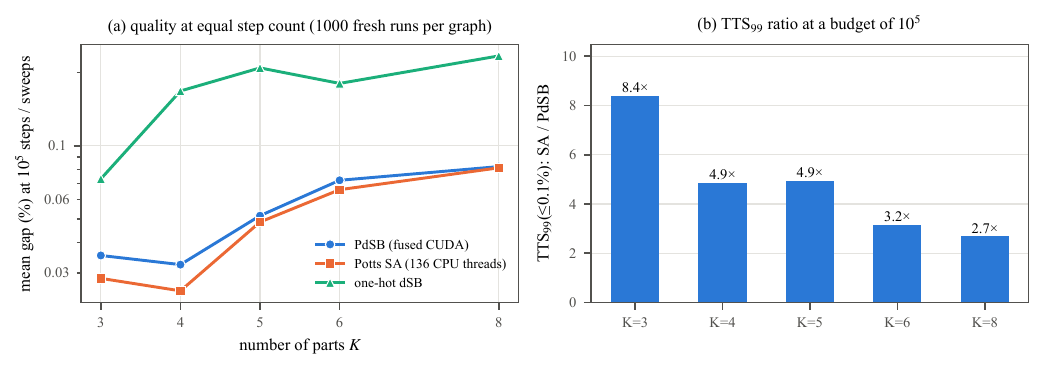}
\caption{Dependence on the number of colours (G1--G5, $10^5$ steps or sweeps, 1000 fresh runs per graph). (a) Mean gap (reference: the frozen MOH values for $K=3,4$, best value found in the main experiments for $K\ge5$). (b) Ratio of $\mathrm{TTS}_{99}$ to a 0.1\% gap, SA over PdSB, at the single budget of $10^5$.}
\label{fig:K}
\end{figure*}

For $K=5,6,8$ (Fig.~\ref{fig:K}), PdSB keeps the quality of SA at equal step count within $0.006$ percentage points (mean gap 0.052\%, 0.072\%, 0.082\% vs.\ 0.049\%, 0.066\%, 0.081\% at $10^5$; at $K=8$ PdSB is better on G1, $p=3\times10^{-3}$), while one-hot dSB stays two to four times worse. At this single budget of $10^5$ steps or sweeps, the time advantage over SA decreases with $K$, from 8.4 times at $K=3$ to 2.7 times at $K=8$ (Fig.~\ref{fig:K}b). These fixed-budget ratios differ from the budget-minimized values of Table~\ref{tab:tts} (6.8 and 4.8 for $K=3,4$), which let each solver use its most efficient tested budget. The decrease with $K$ arises because the cost of a PdSB step grows with the $K$ columns of $H$ and the $K-1$ coordinates per variable (2.5\,ms per $10^5$-step run at $K=3$, 14.6\,ms at $K=8$), whereas a heat-bath sweep scales more mildly (22 to 41\,ms).

\begin{figure*}[t]
\centering
\includegraphics[width=\textwidth]{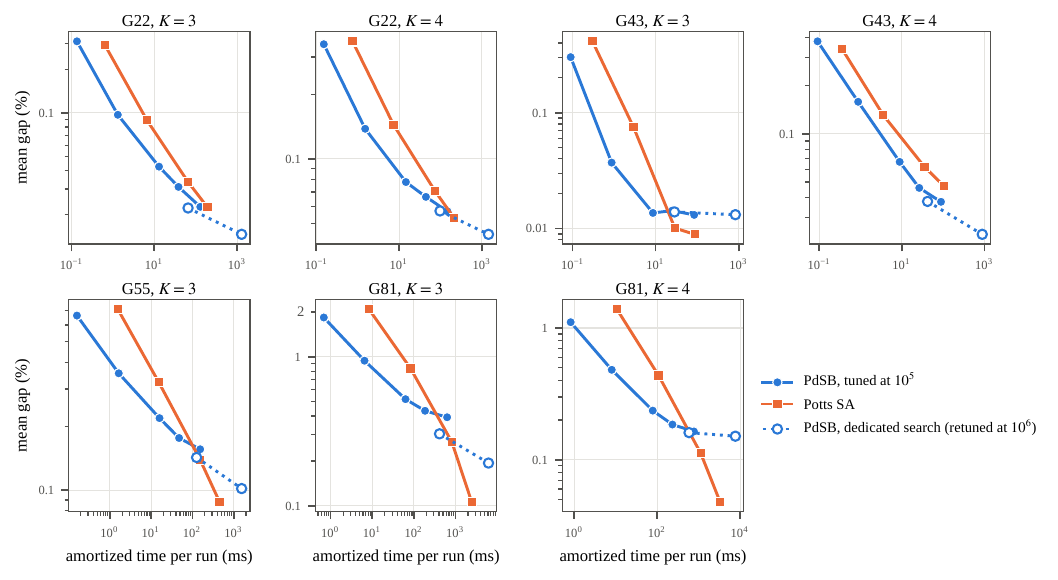}
\caption{Mean gap versus wall-clock time per run on the larger G-set graphs (200 runs per budget; reference: best cut found in our experiments). PdSB with the setting tuned at $10^5$ steps (budgets $10^3$--$10^6$) and SA tuned per graph (budgets $10^3$--$3\times10^5$ sweeps). Open symbols: dedicated-search PdSB results at $10^6$ and $10^7$ steps after selection at $10^6$, taken from the search runs.}
\label{fig:large}
\end{figure*}

\begin{table*}[t]
\centering
\caption{PdSB's seven improvements over external published comparison values, and the G81 $K=4$ result. $\Delta$ is PdSB minus the external comparison audited in~\cite{chen2026records}, excluding our own release (comparison-source audit dated October 15, 2026). The released best column gives the separately archived value across methods.}
\label{tab:records}
\setlength{\tabcolsep}{5pt}
\begin{tabular}{@{}lcrrrrl@{}}
\toprule
Instance & $K$ & External & PdSB & $\Delta$ & Released best & Source / relation to PdSB\\
\midrule
G1  & 5 & 17705 & \textbf{17706} & $+1$ & 17706 & PdSB matches\\
G2  & 5 & 17707 & \textbf{17710} & $+3$ & 17710 & PdSB matches\\
G3  & 5 & 17703 & \textbf{17705} & $+2$ & 17705 & PdSB matches\\
G4  & 5 & 17709 & \textbf{17710} & $+1$ & 17710 & PdSB matches\\
G22 & 4 & 18776 & \textbf{18787} & $+11$ & 18787 & PdSB matches\\
G55 & 3 & 12432 & \textbf{12436} & $+4$ & 12437 & SA; 1 above PdSB\\
G81 & 3 & 16392 & \textbf{16498} & $+106$ & 16510 & SA; 12 above PdSB\\
\midrule
G81 & 4 & 16670 & 16654 & $-16$ & 16666 & SA; below external value\\
\bottomrule
\end{tabular}
\end{table*}

\subsection{Larger and sparse graphs}
On the larger graphs both PdSB and SA were tuned per graph. G55 with $K=4$ and G70 with $K=3,4$ admit proper colourings (cut $=W_{\mathrm{tot}}$); both methods find them in essentially every run, and PdSB does so 10--14 times faster (0.2--0.6\,ms vs.\ 2.3--5.8\,ms per run). For the remaining instances, Fig.~\ref{fig:large} compares the two at equal wall-clock time. Up to about $10^5$ PdSB steps (9--78\,ms per run) PdSB reaches a 1.5--2.2 times smaller mean gap than SA given the same time on every instance, and up to 5 times smaller on G43 with $K=3$ at $10^4$ steps; for example, on G81 with $K=4$ the gaps are 0.236\% and 0.513\% at 78\,ms. At $10^6$ steps the curves cross on G43 ($K=3$), G55 ($K=3$) and G81: there PdSB saturates (G81, $K=3$: 0.519\% at $10^5$, 0.393\% at $10^6$ with the setting tuned at $10^5$), while SA at $3\times10^5$ sweeps continues to improve (0.106\% in 2.4\,s). Re-tuning PdSB at $10^6$ steps and running $10^7$ steps (open symbols) helps (0.193\% for G81, $K=3$, in 6.2\,s) but does not close the gap. On sparse, highly frustrated graphs SA therefore remains preferable when the highest quality is required and time is not limited; PdSB is preferable for short and medium time budgets.

\section{G-Set Record Search and Certified Solutions}\label{sec:records}
A dedicated PdSB search exceeds the external published comparison values on seven G-set graph/colour pairs: G1--G4 with $K=5$, G22 with $K=4$, G55 with $K=3$, and G81 with $K=3$. The gains are $+1,+3,+2,+1,+11,+4$ and $+106$, respectively (Table~\ref{tab:records}). Unpolished PdSB outputs from the main experiments and the dedicated search also match 17 further external literature values, and the search supplies reference cuts for $K=6,8$. The best solutions across all our solvers, with verification material, are archived in a separate Zenodo release~\cite{chen2026records}.

\emph{PdSB search.} In addition to the main experiments, a dedicated search used 25 settings with 40 runs each at $10^6$ steps, up to three selected settings with 1000 runs each at $10^6$ steps, and one selected setting with 200 runs at $10^7$ steps on 22 nontrivial instances. Depending on the retained settings, the search used 3200 or 4200 trajectories per instance (14 and eight instances, respectively), for 78,400 trajectories across the 22 instances. The summed dynamics time was approximately 4.8 GPU-hours, excluding setup and post-processing. The best unpolished PdSB colouring and its origin were stored; optional 1-flip polishing of the saved best colourings did not improve their values. This search budget is not included in the quality and timing comparisons of Section~\ref{sec:results}.

\emph{Attribution and comparisons.} Table~\ref{tab:records} distinguishes the PdSB outputs from the release's best certificates across methods. PdSB attains the released values on G1--G4 with $K=5$ and G22 with $K=4$. SA supplies the larger released values on G55 ($K=3$: 12437), G81 ($K=3$: 16510; $K=4$: 16666), and G3 ($K=6$: 18254, versus PdSB's 18252). The release records seven external-literature improvements, 17 matches and ten reference values without an identified comparable published baseline, plus an additional G81 $K=4$ partition.

\emph{Signed-graph results.} PdSB reaches 16498 on G81 Max-3-Cut, exceeding the external comparison 16392 by 106; the best released SA certificate reaches 16510. For Max-4-Cut, Shao and Wu report 16670 in the Gurobi column of Table~3~\cite{shao2025ode}. PdSB's 16654 and the released 16666 remain below that value, so this pair is not counted among the seven improvements. G81 objectives are signed-weight sums; all values in Table~\ref{tab:records} use this convention.

\emph{Verification and scope.} The release provides SHA-256 digests of the graphs and solutions and two independent, dependency-free Python verifiers that recompute the cuts; one of them also checks all single-vertex colour changes, so the 1-flip local optimality of every saved colouring is verified directly. The code repository separately retains the PdSB outputs and their FP64 edge-list checks. The three partitions that cut every edge of a positive-weight graph are globally optimal; for the others, verification establishes feasibility and cut value but not optimality. Because the dedicated-search budgets differ between solvers, Table~\ref{tab:records} is not a fair PdSB-versus-SA comparison.

\section{Discussion}\label{sec:discussion}
\emph{What the simplex changes.} The contribution is a dSB construction that joins a classical Potts embedding to a simplex collision rule and discrete local fields. Exactness of the vertex objective alone does not imply monotone energy descent. The geometric mechanism is more specific: a unique frozen best response is selected by the constrained local potential as the restoring coefficient vanishes (Proposition~\ref{prop:selection}), and the ideal zero-momentum vertex fixed points coincide with 1-flip optima (Proposition~\ref{prop:fixed}). Ties, finite-time motion and simultaneous field changes limit both interpretations. The geometry respects full label-permutation symmetry away from readout ties, avoiding the cyclic ordering of the single-cosine clock interaction. Label-dependent stability in multi-harmonic oscillator Potts models is a related, distinct issue~\cite{ekanayake2026}; exactness of a discrete objective alone does not establish symmetry of the continuous dynamics.

\emph{Position among Potts machines.} Exact Potts phase constructions~\cite{cheng2025}, Potts bifurcation dynamics~\cite{yun2025}, and simplex relaxations~\cite{wu1982,frieze1997,shen2025fem,miri2026} are established prior work. The normal-momentum removal principle is also shared with clock-dSB~\cite{chen2026clock}. PdSB's distinguishing construction combines the regular-simplex hull with bilinear discrete-state coupling and an inelastic collision map. Its analysis connects the absorbing normal cones of the hull to categorical best responses.

\emph{Lower instance-specific tuning sensitivity.} The common PdSB pair $(\Delta t,\xi)=(0.5,0.75)$ is grid-best in 23 of 30 G1--G5 cells, and its worst mean-cut loss from reusing that pair is less than one (Section~\ref{sec:tuning}). The row-norm normalization makes the normalized force $c_0F_i$ invariant to a uniform positive rescaling of all edge weights, which removes one basic source of gain retuning in PdSB; in the present SA implementation, temperatures are in objective-energy units and must scale with those weights. SA becomes a strong comparator only after the temperature range is adapted to the graph: warmer final temperatures on G1--G5, but much colder starts on sparse G55/G81. Larger $K$ and longer horizons also motivate retuning PdSB; its preferred gain and time step move within compact ranges in the tested grids.

\emph{Performance regime.} The per-step cost grows with $K$, and at a fixed $10^5$-step/sweep budget the measured advantage over SA decreases from 8.4 to 2.7 between $K=3$ and $K=8$. PdSB is strongest at short and medium time budgets; cold SA continues to improve at long horizons on several sparse frustrated graphs such as G55 and G81.

\emph{Practical relevance.} In conflict-based channel or slot allocation, solution quality controls the remaining pairwise penalty and $K$ fixes the number of available resources. Fast batched search can support offline planning, repeated interference scenarios and exploration of several candidate allocations. PdSB provides many such candidates while retaining the standard categorical objective. Deployment-specific capacities, prohibited assignments and channel-dependent interactions must be included when the application requires them; the G-set experiments measure the underlying weighted partitioning task.

\emph{A polytope-wall viewpoint.} Binary dSB uses an interval, clock-dSB a disk (or, prospectively, a polygon), and PdSB a simplex. The discrete interaction and the feasible geometry should be chosen together: simplex edges treat all categorical substitutions equally, while small clock-phase moves follow a cycle. Hypersimplices for fixed-cardinality choices and the Birkhoff polytope for permutations suggest further wall geometries, but cheap projection, suitable readout, objective encoding and useful dynamics must each be established. We leave these extensions to future work.

\section{Conclusion}
PdSB extends dSB to standard Potts variables through a regular-simplex state space, discrete local fields and an inelastic simplex wall, and shows that the one-hot advantage reported for five Potts-machine dynamics~\cite{frederiksen2026} is not intrinsic to native Potts representations. On the same G1--G5 instances, PdSB reduces the published one-hot reference's mean gap by 2.8-fold for $K=3$ and 5.5-fold for $K=4$, and it also outperforms one-hot dSB run with the same integrator. The geometry explains this behaviour: a generic frozen field selects a single simplex vertex, and ideal zero-momentum vertex fixed points coincide with categorical 1-flip optima. In practice, one common parameter pair matches 23 of 30 grid-selected mean results on G1--G5, and the fused GPU implementation reaches a 0.1\% gap 6.8 and 4.8 times faster than a tuned 136-thread CPU Potts annealer for $K=3$ and $K=4$, remaining 2.7 times faster at $K=8$ under a fixed $10^5$-step budget. A dedicated PdSB search exceeds seven external literature comparison values, including G81 Max-3-Cut by 106, and PdSB outputs match 17 others, with certificates archived separately~\cite{chen2026records}. The simplex wall thus provides an effective native Potts extension of dSB.

\appendices
\section{Hyper-Parameter Grids}\label{app:grids}
The code repository lists the exact archived grids and seeds in {\fontfamily{pcr}\fontseries{m}\selectfont parameter\_grids.csv}; the ranges below summarize those settings. The archive retains the earlier settings as grids expand. The G1--G5 PdSB grid grows from nine to 30 points; the original nine contain all E1 selected minima. The corresponding SA grids grow from two to 18 to 41 settings. On the nontrivial larger instances, the SA grids grow from two to eight to 21 settings, with lower starting temperatures added in the last two stages. Stage comparisons in Fig.~\ref{fig:tuning} restrict the final tuning archive to these nested parameter sets; overlapping snapshots are not counted as independent runs.

\begin{itemize}\raggedright
\item PdSB: $\xi\in\{0.35,0.5,0.75,1,1.25,1.5\}\times\Delta t\in\{0.25,0.35,0.5,0.75,1\}$; for $K\ge5$ also $\xi\in\{1.75,2\}$; on the larger graphs also $\Delta t\in\{1.25,1.5,2\}$. Record search: $\xi\in\{0.35,\dots,1.25\}$ ($K\le4$) or $\{0.75,\dots,2\}$ ($K\ge5$) $\times\Delta t\in\{0.5,0.75,1,1.25,1.5\}$.
\item PbSB: $\xi\in\{0.25,0.35,0.5,0.75,1\}\times\Delta t\in\{0.05,0.1,0.15,0.25\}$. PdSB-sphere: $\xi\in\{0.75,1,1.5,2,3\}\times\Delta t\in\{0.2,\dots,0.75\}$. Clock-dSB: $\xi\in\{0.1,\dots,2\}\times\Delta t\in\{0.25,0.35,0.5,1\}$.
\item One-hot dSB: penalty $A\in\{1,2,4\}$, field scale $\zeta\in\{0.3,\dots,1.2\}$, then $\xi\in\{0.25,\dots,1\}\times\Delta t\in\{0.35,\dots,1\}$ at the selected $\zeta$ ($A=2$).
\item Ref-IM: $(B/A)n\in\{100,\dots,200\}$, $\zeta\in\{0.40,\dots,0.70\}$ ($K=3$) and $(B/A)n\in\{150,\dots,250\}$, $\zeta\in\{0.50,\dots,0.80\}$ ($K=4$) as in~\cite{frederiksen2026}; extension on G1 up to $(B/A)n=300$ ($K=3$) and $360$ ($K=4$).
\item Potts SA: $T_0\in\{0.5,\dots,6\}\times T_1\in\{0.05,\dots,0.5\}$ (41 points); on the larger graphs per-graph grids including $T_0\in\{0.25,0.35,0.5\}\times T_1\in\{0.01,0.02,0.035,0.05\}$.
\end{itemize}

\section*{Data and Code Availability}
The PdSB code and experimental data are available at \PdSBrepo. The G-set solution certificates are archived on Zenodo~\cite{chen2026records}.

\section*{Acknowledgments}
Yaocheng Chen thanks the S\~ao Paulo Research Foundation (FAPESP) for the
post-doctoral fellowship (grant n\textsuperscript{o} 25/25586-5) and acknowledges
support from FAPESP grant n\textsuperscript{o} 2021/02120-0.
Generative artificial intelligence (AI) tools (OpenAI ChatGPT and Anthropic Claude) were used to assist
with software development and language editing; the authors reviewed and
verified all AI-assisted output and are responsible for the manuscript and the
software.

\section*{Conflict of interest}
The authors declare no conflicts of interest.

\bibliographystyle{IEEEtran}
\bibliography{refs}

\begingroup
\patchcmd{\IEEEbiographynophoto}
  {\vskip 4\baselineskip plus 1fil minus 0\baselineskip}
  {\vskip 1.5\baselineskip}
  {}{\PackageError{PdSB}{Biography spacing patch failed}{Check the IEEE Access template.}}
\raggedbottom
\newpage
\begin{IEEEbiographynophoto}{Jiapei Zhuang}
received the Ph.D. degree from National Tsing Hua University in 2022. He was a Postdoctoral Fellow at the Southern University of Science and Technology. In 2024, he joined the Quantum Science Center of Guangdong-Hong Kong-Macao Greater Bay Area as an Assistant Researcher. His research interests include quantum algorithms, quantum computing, cold-atom quantum simulation, and AI for Science. His ORCID is \href{https://orcid.org/0000-0002-9140-5139}{0000-0002-9140-5139}.
\end{IEEEbiographynophoto}

\begin{IEEEbiographynophoto}{Yaocheng Chen}
received the B.S. degree in physics and electronics from Central South University in 2015, and the M.S. and Ph.D. degrees in physics from National Taiwan University in 2017 and 2025, respectively. He is a FAPESP postdoctoral fellow at IAG-USP, Universidade de S\~ao Paulo, Brazil. Previously, he was an algorithm scientist at Jingdong, China; a project researcher and visiting scholar at the Quantum Science Center of Guangdong-Hong Kong-Macao Greater Bay Area; and a KASI postdoctoral fellow at the Korea Astronomy and Space Science Institute (KASI), Republic of Korea. His interests include high-energy astroparticle physics, extragalactic astrophysics, GPU computing and FPGA systems. He is a member of the ASTRI Mini-Array and TAROGE collaborations, the CTAO Consortium and the Space Array team. His previous collaborations include ANITA/PUEO, ARA and BURSTT; he was also a member of the ALMA Total Power GPU Spectrometer (TPGS) team. His ORCID is \href{https://orcid.org/0000-0002-8967-4911}{0000-0002-8967-4911}.
\end{IEEEbiographynophoto}
\EOD
\par
\endgroup

\end{document}